\documentclass[lettersize,journal]{IEEEtran}
\usepackage{amsmath,amsfonts}
\usepackage{amsmath,amssymb,bm}
\usepackage{algorithmic}
\usepackage{algorithm}
\usepackage{array}
\usepackage[caption=false,font=normalsize,labelfont=sf,textfont=sf]{subfig}
\usepackage{textcomp}
\usepackage{stfloats}
\usepackage{url}
\usepackage{verbatim}
\usepackage{graphicx}
\usepackage{xcolor}
\usepackage{soul}
\usepackage{cite}
\usepackage{tikz}
\usepackage{microtype}

\usepackage[hidelinks]{hyperref}
\usetikzlibrary{arrows.meta}
\begin{document}

\title{Metal and Aperture Integral Equations for Fast Full-Wave Analysis of Shielded Planar Superconducting Circuits}

\author{Diletta Badaile, Alessandro Frescura, Francesco Lucchini, Riccardo Torchio
\thanks{The authors are with the Department of Industrial Engineering, University of Padova, via Gradenigo 6/a, 35131, Padova, Italy (diletta.badaile@phd.unipd.it, alessandro.frescura@unipd.it, francesco.lucchini@unipd.it, riccardo.torchio@unipd.it). R. Torchio is also with the Department of Information Engineering, University of Padova, via Gradenigo 6/b, 35131, Padova, Italy. This work was funded by the Italian Ministry of University and Research (MUR) through the Fondo Italiano per la Scienza (FIS 3), under Directorial Decree No. 1802 of 21 November 2024 (project No. [FIS-2024-03189]). The authors used OpenAI Codex to assist with writing and editing the
manuscript. They reviewed the final text and take full responsibility
for its content.}
}


\maketitle

\begin{abstract}

Qubit frequencies and couplings in superconducting quantum circuits
depend on the electromagnetic environment of the Josephson junctions.
Impedance-based quantization uses the junction-port impedance over a
frequency band to predict these quantities. Computing that response in
a shielded planar circuit requires repeated full-wave solutions that
resolve micrometer gaps inside a millimeter-scale package. We present two Integral Equation (IE) solvers
that mesh complementary regions of the chip plane. The Metal IE expands
the electric current on the metallization, while the Aperture IE expands
the equivalent magnetic current in the openings. Both use triangular
Rao--Wilton--Glisson functions and a common layered transmission-line
model. To make driven sweeps efficient, we combine asymptotic subtraction,
spatial static completion with Ewald summation, and reuse of
frequency-independent assembly data. The aperture static correction
is obtained by rescaling the electric-current kernels and applying
the magnetic wall-image parities. Both solvers support voltage-driven
ports and concentrated branches, including air-bridge models.
Benchmarks on a two-pad layout and a transmon cell compare convergence,
memory, and runtime against finite-element simulations (FEM). At comparable mesh convergence on a representative transmon cell,
the Aperture and Metal IEs achieve speedups over FEM of
$7.8\times$ and $5.4\times$ for preparation,
and $61\times$ and $28\times$ per frequency. 
Both solvers are released as open-source
software.
\end{abstract}


\section{Introduction}
\label{sec:intro}

\IEEEPARstart{S}{uperconducting} circuits are among the leading platforms
for quantum information processing. Superconducting processors have
performed computations beyond the reach of brute-force classical
simulation~\cite{arute2019supremacy,kim2023utility} and, more recently,
quantum error correction below the surface-code
threshold~\cite{googleqai2025threshold}; comprehensive reviews of the
platform are given in~\cite{krantz2019guide,blais2021cqed}. The same
circuits also serve as quantum sensors for fundamental physics, most
notably as single-microwave-photon counters in searches for axion and
dark-photon dark
matter~\cite{dixit2021darkmatter,braggio2025axion,moretti2026transmon}.
From an engineering standpoint, these devices are planar microwave circuits
operating at a few gigahertz: Josephson junctions, coplanar-waveguide
resonators, and feedlines printed on a dielectric substrate and enclosed in
a shielding package. Their quantum parameters (e.g.,  qubit frequencies, anharmonicities, couplings,
and decay rates) are set by the electromagnetic environment of the
junctions and can be extracted from  full-wave
simulations~\cite{nigg2012bbq,minev2021epr,roth2023transmon}, so that the
design of a quantum device is, to a large extent, a microwave design
problem.

Two families of methods map the classical electromagnetic response of a
device onto its Hamiltonian. Energy-participation approaches start from the
eigenmodes of the linear structure~\cite{minev2021epr}, whereas black-box
quantization synthesizes an equivalent circuit from the impedance seen at
the junction ports~\cite{nigg2012bbq,solgun2014bbq}; the impedance
description also gives couplings and dispersive shifts directly from the
entries of the multiport impedance matrix~\cite{solgun2019impedance}.
%
All
these approaches rest on solutions of the classical field problem.
Impedance-based extraction requires $Z(\omega)$ over a frequency band
sampled densely enough to support a reliable rational fit, and hence many
driven solutions of the field problem. In a design loop, where the geometry is modified repeatedly, the cost of a
single electromagnetic solution is multiplied by the number of frequency
points and of design iterations, and it becomes the bottleneck of the
workflow. This is one of the main obstacles to the automatic optimization
of complex planar layouts~\cite{levensonfalk2025review,wu2025qda}.

Because the package is a closed perfectly electrically conducting (PEC) cavity, the finite-element method (FEM)
is the natural and dominant simulation tool, available in commercial
solvers~\cite{hfss,comsol} and in open-source ones~\cite{palace};
open-source design workflows have been built around
it~\cite{sommers2025sqdmetal,shanto2024squadds}, and a recent review of
computational electromagnetic methods for these devices is given
in~\cite{elkin2025review}. 
The cost of FEM originates from the volumetric
mesh, which must resolve micrometer-scale gaps and the field singularities
at the metal edges inside millimeter-scale packages: published convergence
studies reach tens of millions of degrees of freedom on parallel computing
resources~\cite{sommers2025sqdmetal}. 

Integral-equation (IE) methods replace the volume mesh with a surface mesh
that supports equivalent sources~\cite{harrington1968,rao1982rwg}. They are
already part of the superconducting design workflow: quasi-static IE
solvers accelerated by the fast multipole method and adaptive cross
approximation, such as Ansys Q3D, are routinely used to extract
the capacitance matrices required by lumped-model
quantization~\cite{minev2021lom}, and IE-based electrostatic simulators
have been proposed for participation-ratio analysis~\cite{wang2026sesq}.
The price of an IE formulation is a dense system matrix, with $O(N^2)$
storage and $O(N^3)$ direct solution in the number $N$ of unknowns, so that
$N$ is the decisive quantity. Fast algorithms---the fast multipole
method~\cite{coifman1993fmm}, adaptive cross
approximation~\cite{zhao2005aca}, hierarchical
matrices~\cite{hackbusch1999hmatrix}, and FFT-based
schemes~\cite{rautio2014ufft,okhmatovski2009pfft}---reduce this cost and are
complementary to the choice of formulation. 

\begin{figure*}[t!]
    \centering
    \includegraphics[width=1\linewidth]{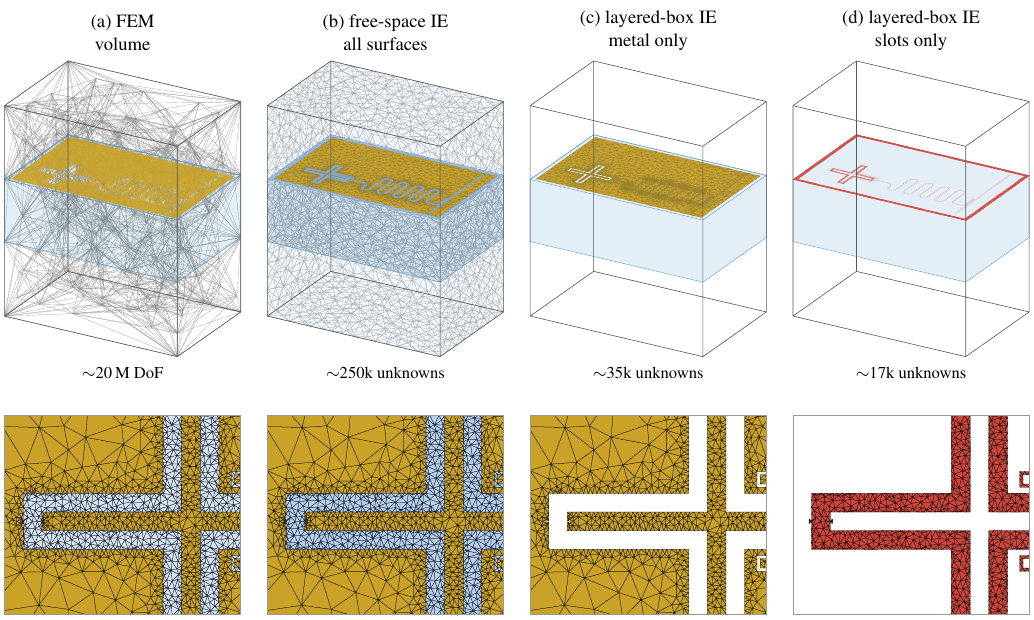}
    \caption{Progressive reduction of the discretized domain, considering the benchmark device described in Section \ref{sec:results}. Top row: a representative mesh for each approach with the approximate number of Dofs/unknowns to be solved for. Bottom row: a detailed view of a region on the chip plane, showing which subdomains are actually discretized. The meshes are illustrative, and it is worth noting that  FEM and IE counts refer to
different types of unknowns.}
    \label{fig:meshes}
\end{figure*}

With the free-space Green's function, every surface must be discretized,
including dielectric interfaces and the walls of the package. 
The Green's function of the shielded layered medium incorporates the
enclosure and dielectric stack into the kernel, so that only the
metallization is meshed~\cite{rautio1987,hill1991,michalski1997,makarenko2026,okhmatovski2024book}.
Resolving the kernel near the source requires many transverse modes,
making direct summation costly and motivating accelerated
schemes~\cite{hashemi1995,kinayman1995,eleftheriades1996fast,delacruz2023ewald}.
In superconducting layouts, however,
the metallization covers most of the plane: ground planes and pads
dominate, while the openings are narrow gaps and clearances
(Fig.~\ref{fig:meshes}). Discretizing the \emph{complement} of the metal is
therefore the next reduction step. This is worthwhile when the metallization dominates---as it
does in most planar superconducting layouts, which are built around a
continuous ground plane.

Generalized aperture networks represent each region by an admittance
operator and couple the regions through equivalent magnetic
currents~\cite{harringtonmautzchang1976,harringtonmautz1991,wang1990}.
Planar precedents include spectral-domain slot-line
analysis~\cite{itoh1980sda} and IEs for shielded coplanar waveguide
(CPW) discontinuities using rectangular rooftop functions and
truncated modal sums~\cite{dib1991jewa,dib1991tmtt}. Air bridges have
been included through quasi-static equivalent circuits for shielded
CPWs~\cite{dib1991airbridge} and through coupled electric- and
magnetic-current IEs for open CPWs~\cite{omarchow1992airbridges}.
Aperture formulations are also used in commercial planar
solvers~\cite{momentum}, in boxed multilayer circuits with arbitrary
metallization and entire-domain aperture bases~\cite{gomezmolina2020men},
and in cavity-backed scattering and shielding
problems~\cite{deshpande1997tp3640,araneo2008,ren2015rfi}.

Efficient analysis of multiscale circuits requires accelerating the
modal series of the shielded Green's function.
On the electric-current side, this is done by extracting the quasi-static
asymptote~\cite{eleftheriades1996fast} and summing its spatial images
by the Ewald method~\cite{park1997shielded}
(see also~\cite{hashemi1995,kinayman1995,delacruz2023ewald}).
Basis--mode projections are frequency independent and can be reused
throughout a sweep~\cite{bozzi2001birme,gomezmolina2020men}.
Entire-domain bases can require a wide modal spectrum when features
are much smaller than the enclosure~\cite{bozzi2001birme}.
Superconducting circuits exemplify this regime, with micrometer gaps
and dense air-bridge networks inside millimeter-scale packages.
Their extensive metallization makes the apertures an attractive
domain to discretize.

This paper develops both the Metal IE and the Aperture IE as efficient
full-wave solvers for shielded planar superconducting circuits. The
Metal IE is well suited to layouts with localized metallization, while
the Aperture IE can reduce the number of unknowns in layouts dominated
by ground planes. The relative cost depends on how finely each domain
must be meshed to achieve the required accuracy. The main contributions of this work are the following: 
\begin{enumerate}
  \item A common modal model for the two RWG discretizations, with
        aperture admittances obtained from the electric-current
        formulation through $Y_p=1/Z_p$. For the aperture formulation,
        we derive a spatial static completion by rescaling the
        electric-current kernels and applying the magnetic parities
        of the side-wall images (Section~\ref{sec:static}).

\item Voltage-driven ports, concentrated branches, and an explicit
      air-bridge surface model for both IE formulations. The bridge
      currents are solved together with the chip response, capturing
      capacitive and inductive loading on the existing chip mesh (Section~\ref{sec:ports}).

  \item A systematic comparison of the Metal IE, the Aperture IE,
        and FEM on a two-pad layout and a transmon cell. We compare
        convergence, memory, and runtime at comparable port-impedance
        error. Both IE solvers reuse frequency-independent quantities
        across the sweep, and we report preparation and per-frequency
        costs separately (Section~\ref{sec:results}).

  \item  The source code for both IE solvers is publicly available in the project repository~\cite{metalapertureie2026}.
\end{enumerate}

Section~\ref{sec:background} defines the physical problem.
Sections~\ref{sec:Metal-IE} and~\ref{sec:aperture} derive the two IEs,
and Section~\ref{sec:contrib} presents the static completion, ports,
and sweep strategy. Section~\ref{sec:results} shows numerical results and comparison against FEM for two formulations.

\section{Problem Statement and Physical Background}
\label{sec:background}

\subsection{Geometry and Modeling Assumptions}
Both the Metal IE and the Aperture IE formulations, described in
Sections~\ref{sec:Metal-IE} and~\ref{sec:aperture}, address the same
physical configuration: a planar circuit embedded in a shielded multilayer
dielectric medium. The shielding is provided by a rectangular cavity bounded
by six PEC walls and occupying the
domain
\begin{equation}
  \Omega=[0,a]\times[0,b]\times[0,h] \subset \mathbb{R}^{3},
  \label{eq:cavity-domain}
\end{equation}
where $a$, $b$, and $h$ are the cavity dimensions along the $x$-, $y$-, and
$z$-axes, respectively. The cavity is filled with $L$ homogeneous and
isotropic dielectric layers stacked along $z$ and numbered from bottom to
top. The $\ell$th layer has thickness $d_{\ell}$, permeability $\mu_{0}$,
and permittivity $\varepsilon_{\ell}=\varepsilon_{r,\ell}\varepsilon_{0}$,
where $\varepsilon_{r,\ell}$ may be complex to account for dielectric
losses, so that $h=\sum_{\ell=1}^{L}d_\ell$. Time-harmonic fields with an
$\exp(j\omega t)$ dependence are assumed and suppressed.

\begin{figure}
    \centering
    \includegraphics[width=1\linewidth]{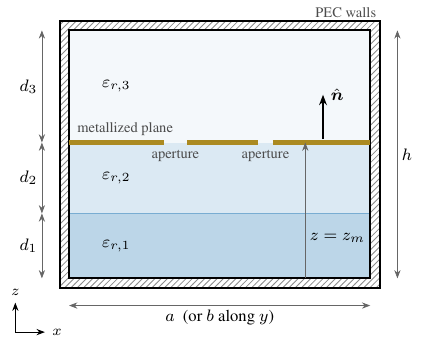}
    \caption{Schematic representation of the shielded layered box for which
    the presented IE solvers are developed: dielectric layers are stacked
    inside a PEC shielding box; a metallized surface with in-plane slots
    (apertures) lies at the interface between two layers and represents the
    chip plane of a typical superconducting quantum device.}
    \label{fig:box}
\end{figure}

The planar circuit lies at the interface $z=z_\mathrm{m}$ between two
adjacent layers. The cross-section of the cavity at this interface is
\begin{equation}
  \mathcal{R}=[0,a]\times[0,b]\times\{z_{\mathrm{m}}\}.
  \label{eq:cross-section}
\end{equation}
The metallization is modeled as a zero-thickness PEC surface occupying the
region $\mathcal{C}\subseteq\mathcal{R}$. It may extend up to the lateral
walls, i.e., $\mathcal C\cap\partial\mathcal R\neq\emptyset$ is allowed, in
which case it is electrically connected to them. The complement
$\mathcal{A}=\mathcal{R}\setminus\mathcal{C}$ is the aperture region, where
the two adjacent layers are in direct contact. The subscripts $+$ and $-$
refer to the portions of the cavity above and below $\mathcal{R}$,
respectively. Fig.~\ref{fig:box} shows an example with $L=3$ layers.
Vertical vias, conductors of finite thickness or conductivity, and metal
patterns at several heights are not considered.

\subsection{Green's Functions of the Shielded Layered Medium}
The total field is the sum of impressed and scattered fields. The dyadic
Green's function $\underline{\underline{\mathbf{G}}}^{PQ}$ gives the field
$P\in\{E,H\}$ due to a unit source of type $Q\in\{J,M\}$. For a surface
current $\mathbf{Q}_{S}$ supported on $\mathcal{S}$, the scattered field is
\begin{equation}
    \big\langle\underline{\underline{\mathbf{G}}}^{PQ};\mathbf{Q}_S
    \big\rangle(\mathbf{r})
    =\int_{\mathcal{S}}
    \underline{\underline{\mathbf{G}}}^{PQ}(\mathbf{r},\mathbf{r}')
    \cdot\mathbf{Q}_S(\mathbf{r}')\,\mathrm{d}\mathbf{r}'.
\end{equation}

We construct the shielded Green's function from that of the laterally
unbounded layered medium by reflecting the source across the lateral
walls. The image signs are chosen so that the total tangential electric
field vanishes on each wall. Poisson summation converts the resulting
image lattice into a series of transverse
harmonics~\cite[Sec.~VIII, eqs.~(71)--(75)]{michalski1997}.


\section{The Metal Integral Equation}
\label{sec:Metal-IE}

This section describes the Metal IE formulation, whose unknown is the
electric surface current density $\mathbf{J}_{S}$ on the metallization
$\mathcal{C}$.

\subsection{Electric Field Integral Equation}
On both faces of the zero-thickness PEC sheet the tangential electric field
vanishes. No equivalent magnetic current is therefore required on
$\mathcal{C}$, and the scattered field is radiated by $\mathbf{J}_{S}$
alone, so that
\begin{equation}
    \mathbf{E}(\mathbf{r}) = \mathbf{E}^{\mathrm{imp}}(\mathbf{r})
    + \big\langle \underline{\underline{\mathbf{G}}}^{EJ};\mathbf{J}_S\big\rangle(\mathbf{r}).
    \label{eqn:E-pec}
\end{equation}
Denoting by the subscript $t$ the component tangential to $\mathcal{R}$,
i.e., $\mathbf{F}_{t}=-\hat{\mathbf{z}}\times(\hat{\mathbf{z}}\times\mathbf{F})$,
the PEC condition $\mathbf{E}_{t}=\mathbf{0}$ on $\mathcal{C}$ yields the
electric field integral equation (EFIE)
\begin{equation}
    -\Big[\big\langle \underline{\underline{\mathbf{G}}}^{EJ};\mathbf{J}_S\big\rangle(\mathbf{r})\Big]_{t}
    = \mathbf{E}^{\mathrm{imp}}_{t}(\mathbf{r}),
    \quad \mathbf{r}\in\mathcal{C}.
    \label{eqn:EFIE-pec}
\end{equation}

\subsection{MoM Discretization of the Metal-IE Formulation}
The method of moments (MoM) is used to solve~\eqref{eqn:EFIE-pec}. The
metallization $\mathcal{C}$ is discretized with a triangular mesh, and an
edge is called active when it is shared by two triangles; the number of
active edges is denoted by $N_{\mathcal{C}}$. The electric surface current density is expanded as
\begin{equation}
    \mathbf{J}_{S}(\mathbf{r}) = \sum_{j=1}^{N_{\mathcal{C}}}
    \mathbf{f}_{j}(\mathbf{r})I_{j},
    \label{eqn:J-exp}
\end{equation}
where $\mathbf{f}_{j}$ is the RWG function~\cite{rao1982rwg} associated with
the $j$th active edge, normalized by omitting the edge length, so that
$I_{j}$ is the total current crossing the edge, in amperes.

Substituting~\eqref{eqn:J-exp} into~\eqref{eqn:EFIE-pec} and testing with
the same RWG functions (Galerkin method) gives
\begin{equation}
    \mathbf{Z}\mathbf{I}=\mathbf{V},
    \label{eqn:ZIV}
\end{equation}
where $\mathbf{I}$ collects the current coefficients. The impedance
matrix $\mathbf{Z}$ has entries, in ohms,
\begin{equation}
    [\mathbf{Z}]_{ij}
    =-\int_{\mathcal{S}_i}\mathbf{f}_i(\mathbf{r})\cdot
      \int_{\mathcal{S}_j}
      \underline{\underline{\mathbf{G}}}^{EJ}(\mathbf{r},\mathbf{r}')
      \cdot\mathbf{f}_j(\mathbf{r}')\,
      \mathrm{d}\mathbf{r}'\,\mathrm{d}\mathbf{r},
    \label{eqn:Z-entry}
\end{equation}
where $\mathcal{S}_i$ is the support of $\mathbf{f}_i$. The excitation
vector has entries
$[\mathbf{V}]_i=\int_{\mathcal{S}_i}\mathbf{f}_i(\mathbf{r})\cdot
\mathbf{E}^{\mathrm{imp}}(\mathbf{r})\,\mathrm{d}\mathbf{r}$, in volts.
Since the RWG functions are tangential to $\mathcal{R}$, they select
the tangential components of $\mathbf{E}^{\mathrm{imp}}$ in the
excitation integral and the tangential block of the Green's function
in~\eqref{eqn:Z-entry}.

\subsection{Modal Assembly of the Impedance Matrix}
\label{sec:modal-Z}
At $z=z'=z_{\mathrm{m}}$, the PEC image signs
and spectral parities give~\cite[Table~I and eq.~(73)]{michalski1997}
\begin{equation}
    G_{\gamma\gamma'}^{EJ}(\mathbf{r},\mathbf{r}')
    = \sum_{m,n=0}^{\infty}
      \alpha_{mn}\tilde{G}^{EJ}_{\gamma\gamma'}(\mathbf{k}_{mn})\,
      \psi_{mn}^{\gamma}(\mathbf{r})\,\psi_{mn}^{\gamma'}(\mathbf{r}'),
    \label{eqn:G-modal}
\end{equation}
where $\gamma, \gamma',\in\{x,y\}$,  $\mathbf{k}_{mn}=\hat{\mathbf{x}}k_{xm}+\hat{\mathbf{y}}k_{yn}$,
with $k_{xm}=m\pi/a$ and $k_{yn}=n\pi/b$. The modal weight is
$\alpha_{mn}=\eta_m\eta_n/(ab)$, with $\eta_0=1$ and $\eta_p=2$ for $p>0$. The modal functions are
\begin{align}
    \psi_{mn}^{x}(\mathbf{r}) &= \cos(k_{xm}x)\sin(k_{yn}y),\\
    \psi_{mn}^{y}(\mathbf{r}) &= \sin(k_{xm}x)\cos(k_{yn}y).
\end{align}
Both vanish for $(m,n)=(0,0)$.

For source and observation points on $z=z_{\mathrm{m}}$, the tangential
spectral Green's function is determined by the impedance seen by a unit shunt current source on the TM and TE equivalent
lines~\cite[eq.~(28)]{michalski1997}. In layer $\ell$, both lines have
vertical propagation constant
\begin{equation}
    k_{z,\ell}=\sqrt{k_0^2\varepsilon_{r,\ell}-k_{mn}^2},
    \qquad \operatorname{Im}k_{z,\ell}\leq 0,
    \label{eqn:kz}
\end{equation}
where $k_0=\omega\sqrt{\mu_0\varepsilon_0}$ and $k_{mn}=|\mathbf{k}_{mn}|$.
For each polarization $p\in\{\mathrm{TE},\mathrm{TM}\}$, cascading the line
sections from the two PEC short circuits at $z=0$ and $z=h$ gives the
input impedances $Z_{\mathrm{bot},p,mn}$ and $Z_{\mathrm{top},p,mn}$
at $z=z_{\mathrm{m}}$~\cite[Sec.~VI]{michalski1997}. The shunt source sees
the two stacks in parallel~\cite{itoh1980sda,rautio1987},
\begin{equation}
    Z_{p,mn}=
    \frac{Z_{\mathrm{bot},p,mn}Z_{\mathrm{top},p,mn}}
         {Z_{\mathrm{bot},p,mn}+Z_{\mathrm{top},p,mn}}.
    \label{eqn:Z-parallel}
\end{equation}

The spectral components in~\eqref{eqn:G-modal} are
$\tilde{G}^{EJ}_{\gamma\gamma'}=-[\mathbf{D}^{Z}_{mn}]_{\gamma\gamma'}$.
With $\hat{\mathbf{u}}_{mn}=\mathbf{k}_{mn}/k_{mn}$,
$\hat{\mathbf{v}}_{mn}=\hat{\mathbf{z}}\times\hat{\mathbf{u}}_{mn}$,
and $\mathbf{I}_2$ the $2\times2$ identity, the modal impedance matrix is
\begin{align} 
    \mathbf{D}^{Z}_{mn}
    &=Z_{\mathrm{TM},mn}\hat{\mathbf{u}}_{mn}\hat{\mathbf{u}}_{mn}^{\mathsf{T}}
     +Z_{\mathrm{TE},mn}\hat{\mathbf{v}}_{mn}\hat{\mathbf{v}}_{mn}^{\mathsf{T}}
    \nonumber\\
    &=Z_{\mathrm{TE},mn}\mathbf{I}_{2}
     +\frac{Z_{\mathrm{TM},mn}-Z_{\mathrm{TE},mn}}{k_{mn}^{2}}\,
      \mathbf{k}_{mn}\mathbf{k}_{mn}^{\mathsf{T}}.
    \label{eqn:DZ}
\end{align}
Substituting~\eqref{eqn:G-modal} into~\eqref{eqn:Z-entry} separates the
source and test integrals into the RWG projections
\begin{equation}
    B_{\gamma,j}^{mn}=\int_{\mathcal{S}_{j}}f_{j,\gamma}(\mathbf{r})\,
    \psi_{mn}^{\gamma}(\mathbf{r})\,\mathrm{d}\mathbf{r},
    \qquad \gamma\in\{x,y\}.
    \label{eqn:B-proj}
\end{equation}

In practice, the series is truncated to the set
$\mathcal{K}_{MN}=\{(m,n):0\le m\le M,\ 0\le n\le N,\ (m,n)\neq(0,0)\}$ of
$K=|\mathcal{K}_{MN}|$ modes. Collecting the projections in the matrix
$\mathbf{B}_{\mathcal{C}}\in\mathbb{R}^{2K\times N_{\mathcal{C}}}$, whose
two rows for each retained mode contain $B_{x,j}^{mn}$ and $B_{y,j}^{mn}$,
and the weighted modal matrices in the block-diagonal matrix
$\mathbf{D}^{Z}=\operatorname{blkdiag}(\alpha_{mn}\mathbf{D}^{Z}_{mn})$, the
truncated impedance matrix takes the compact form
\begin{equation}
    \mathbf{Z}^{(M,N)}=\mathbf{B}_{\mathcal{C}}^{\mathsf{T}}\,
    \mathbf{D}^{Z}\,\mathbf{B}_{\mathcal{C}}.
    \label{eqn:Z-global}
\end{equation}
Since the RWG and modal functions are real, $\mathbf{Z}^{(M,N)}$ is complex
symmetric.

\section{The Aperture Integral Equation}
\label{sec:aperture}

This section describes the Aperture IE formulation, whose unknown is an
equivalent magnetic surface current density $\mathbf{M}_S$ on the aperture region
$\mathcal{A}$.

\subsection{Shorted-Aperture Equivalent Problem}
A fictitious PEC sheet closing $\mathcal{A}$ splits the original cavity
at $z=z_{\mathrm{m}}$ into the upper and lower shielded subcavities
$\Omega_{+}$ and $\Omega_{-}$. The equivalence principle recovers the
original fields in each subcavity by placing on the shorted aperture the
magnetic surface current density
\begin{equation}
    \mathbf{M}_{S\pm}(\mathbf{r})
    =\mp\hat{\mathbf{z}}\times\mathbf{E}_{\pm}(\mathbf{r}),
    \quad \mathbf{r}\in\mathcal{A},
    \label{eqn:MS+-def}
\end{equation}
where $\mathbf{E}_{\pm}$ is the original electric field on each side.
The tangential electric field vanishes on the metallization, so the
equivalent currents are supported on $\mathcal{A}$. Each current radiates
through the Green's function of its own shorted subcavity.

\subsection{Aperture Integral Equation}
Continuity of the tangential electric field across $\mathcal{A}$ gives
$\mathbf{M}_{S+}=-\mathbf{M}_{S-}=\mathbf{M}_{S}$. On each side, the total
magnetic field is the sum of the impressed field and the field radiated
by $\mathbf{M}_{S\pm}$. Enforcing continuity of the tangential magnetic
field for $\mathbf{r}\in\mathcal A$ gives
\begin{equation}
    \Big[\big\langle
    \underline{\underline{\mathbf{G}}}_{\Sigma}^{HM};\mathbf{M}_S
    \big\rangle(\mathbf{r})\Big]_t
    =\mathbf{H}_{-,t}^{\mathrm{imp}}(\mathbf{r})
     -\mathbf{H}_{+,t}^{\mathrm{imp}}(\mathbf{r}),
    \label{eqn:aperture-ie}
\end{equation}
where $\underline{\underline{\mathbf{G}}}_{\Sigma}^{HM}
=\underline{\underline{\mathbf{G}}}_{+}^{HM}
+\underline{\underline{\mathbf{G}}}_{-}^{HM}$ is the sum of the
magnetic-field Green's functions of the two subcavities.

\subsection{MoM Discretization of the Aperture IE Formulation}
The aperture region $\mathcal{A}$ is discretized with a triangular mesh,
whose $N_{\mathcal{A}}$ active edges are its inner edges. The magnetic
surface current density is expanded as
\begin{equation}
    \mathbf{M}_{S}(\mathbf{r}) = \sum_{j=1}^{N_{\mathcal{A}}}
    \mathbf{f}_{j}(\mathbf{r})V_{j},
    \label{eqn:MS-exp}
\end{equation}
where $\mathbf{f}_{j}$ is the normalized RWG function associated with the
$j$th active edge, as in~\eqref{eqn:J-exp}, and $V_{j}$ is the
corresponding coefficient, in volts.

Substituting~\eqref{eqn:MS-exp} into~\eqref{eqn:aperture-ie}, testing with
the same RWG functions, and reversing the sign of both sides gives the
counterpart of~\eqref{eqn:ZIV},
\begin{equation}
    \mathbf{Y}\mathbf{V}=\mathbf{I},
    \label{eqn:YVI}
\end{equation}
where $\mathbf{V}$ collects the magnetic-current coefficients. The
admittance matrix $\mathbf{Y}$ has entries, in siemens,
\begin{equation}
    [\mathbf{Y}]_{ij}
    =-\int_{\mathcal{S}_i}\mathbf{f}_i(\mathbf{r})\cdot
      \int_{\mathcal{S}_j}
      \underline{\underline{\mathbf{G}}}_{\Sigma}^{HM}(\mathbf{r},\mathbf{r}')
      \cdot\mathbf{f}_j(\mathbf{r}')\,
      \mathrm{d}\mathbf{r}'\,\mathrm{d}\mathbf{r}.
    \label{eqn:Y-entry}
\end{equation}
The excitation vector has entries
$[\mathbf{I}]_i=\int_{\mathcal{S}_i}\mathbf{f}_i(\mathbf{r})\cdot
(\mathbf{H}_{+}^{\mathrm{imp}}(\mathbf{r})-\mathbf{H}_{-}^{\mathrm{imp}}(\mathbf{r}))
\,\mathrm{d}\mathbf{r}$, in amperes.

\subsection{Modal Assembly of the Admittance Matrix}
\label{sec:duality}
Reversing the image signs for magnetic
sources~\cite[Table~I]{michalski1997} gives the modal functions
$\phi_{mn}^{x}=\psi_{mn}^{y}$ and $\phi_{mn}^{y}=\psi_{mn}^{x}$. The projection
matrix $\mathbf{B}_{\mathcal{A}}\in\mathbb{R}^{2K\times N_{\mathcal{A}}}$ is
computed by~\eqref{eqn:B-proj} on the aperture mesh with $\phi_{mn}^{\gamma}$
in place of $\psi_{mn}^{\gamma}$.

A unit series voltage source on either shorted stack drives a current
equal to the input admittance of that stack~\cite[eq.~(31)]{michalski1997}.
For each polarization, the two admittances add and follow
from~\eqref{eqn:Z-parallel},
\begin{equation}
    Y_{p,mn}=\frac{1}{Z_{\mathrm{top},p,mn}}
           +\frac{1}{Z_{\mathrm{bot},p,mn}}
           =\frac{1}{Z_{p,mn}}.
    \label{eqn:Y-duality}
\end{equation}
The spectral components of
$\underline{\underline{\mathbf{G}}}_{\Sigma}^{HM}$ are
$\tilde{G}^{HM}_{\Sigma,\gamma\gamma'}=-[\mathbf{D}^{Y}_{mn}]_{\gamma\gamma'}$,
with
\begin{align}
    \mathbf{D}^{Y}_{mn}
    &=Y_{\mathrm{TE},mn}\hat{\mathbf{u}}_{mn}\hat{\mathbf{u}}_{mn}^{\mathsf{T}}
     +Y_{\mathrm{TM},mn}\hat{\mathbf{v}}_{mn}\hat{\mathbf{v}}_{mn}^{\mathsf{T}}
    \nonumber\\
    &=Y_{\mathrm{TM},mn}\mathbf{I}_2
     +\frac{Y_{\mathrm{TE},mn}-Y_{\mathrm{TM},mn}}{k_{mn}^{2}}\,
      \mathbf{k}_{mn}\mathbf{k}_{mn}^{\mathsf{T}}.
    \label{eqn:D-Y}
\end{align}
Using the same mode set $\mathcal{K}_{MN}$ and
$\mathbf{D}^{Y}=\operatorname{blkdiag}(\alpha_{mn}\mathbf{D}^{Y}_{mn})$
gives the complex-symmetric admittance matrix
\begin{equation}
    \mathbf{Y}^{(M,N)}=\mathbf{B}_{\mathcal{A}}^{\mathsf{T}}\,
    \mathbf{D}^{Y}\,\mathbf{B}_{\mathcal{A}}.
    \label{eqn:Y-global}
\end{equation}

\section{Making the Metal and Aperture IE Formulations Accurate and Fast}
\label{sec:contrib}

\subsection{Convergence Acceleration of the Modal Series}
\label{sec:static}
High-$k_{mn}$ harmonics govern the short-range behavior of the kernels.
Resolving a feature of size $d$ requires transverse wavenumbers of order
$1/d$. Direct modal summation is therefore costly for micrometer gaps
in millimeter-scale cavities, and the truncated aperture matrix is
rank deficient if the retained projections do not span the RWG space.

To accelerate convergence of the modal series, we apply Kummer's
transformation~\cite{kinayman1995,eleftheriades1996fast,park1997shielded},
which gives the exact decomposition
\begin{equation}
    \underline{\underline{\mathbf{G}}}
    =\big(\underline{\underline{\mathbf{G}}}
          -\underline{\underline{\mathbf{G}}}^{a}\big)
     +\underline{\underline{\mathbf{G}}}^{a},
    \label{eq:Kummer}
\end{equation}
where $\underline{\underline{\mathbf{G}}}^{a}$ is the auxiliary static
kernel. We expand the subtracted term in cavity modes and retain the same
harmonics as in the full-wave expansion. Instead,  we evaluate the added term
directly from the full spatial representation of the same kernel.
This gives the completed Galerkin matrices
\begin{align}
    \mathbf{Z}^{(M,N)}_{\mathrm{c}}
    &=\mathbf{B}_{\mathcal{C}}^{\mathsf{T}}
      \big(\mathbf{D}^{Z}-\mathbf{D}^{Z,a}\big)\mathbf{B}_{\mathcal{C}}
      +\mathbf{Z}^{a},
    \label{eq:Zc}\\
    \mathbf{Y}^{(M,N)}_{\mathrm{c}}
    &=\mathbf{B}_{\mathcal{A}}^{\mathsf{T}}
      \big(\mathbf{D}^{Y}-\mathbf{D}^{Y,a}\big)\mathbf{B}_{\mathcal{A}}
      +\mathbf{Y}^{a}.
    \label{eq:Yc}
\end{align}

The auxiliary block-diagonal matrices $\mathbf{D}^{Z,a}$ and
$\mathbf{D}^{Y,a}$ use the same weights $\alpha_{mn}$ and cutoff
$\mathcal{K}_{MN}$ as the full modal matrices. The spatial matrices
$\mathbf{Z}^{a}$ and $\mathbf{Y}^{a}$ include the full auxiliary sums.
The completed matrices thus use the exact blocks for retained harmonics
and their static approximations beyond the cutoff.

For large $k_{mn}$, \eqref{eqn:kz} gives $k_{z,\ell}\simeq-jk_{mn}$ and
the field decays over a distance of order $1/k_{mn}$. The static
approximation uses the two half-spaces adjacent to $z=z_{\mathrm{m}}$,
with permittivities $\varepsilon_{-}$ and $\varepsilon_{+}$, and retains
the lateral PEC walls. Taking the leading isotropic and longitudinal
terms of~\eqref{eqn:DZ} and~\eqref{eqn:D-Y} gives
\begin{align}
    \mathbf{D}^{Z,a}_{mn}
    &=\frac{j\omega\mu_0}{2k_{mn}}\mathbf{I}_2
      +\frac{1}{j\omega(\varepsilon_{-}+\varepsilon_{+})}
       \frac{\mathbf{k}_{mn}\mathbf{k}_{mn}^{\mathsf{T}}}{k_{mn}},
    \label{eq:DZa}\\
    \mathbf{D}^{Y,a}_{mn}
    &=s\,\mathbf{D}^{Z,a}_{mn},
    \qquad s=\frac{2(\varepsilon_{-}+\varepsilon_{+})}{\mu_0}.
    \label{eq:DYa}
\end{align}
The two terms of~\eqref{eq:DZa} correspond to the quasi-static vector
and scalar potentials~\cite{michalski1997}.

The spatial matrices
 $\mathbf{Z}^{a}$ and $\mathbf{Y}^{a}$
 have the mixed-potential form
\begin{align}
    \mathbf{Z}^{a}&=j\omega\big(\mathbf{L}^{x}_{\mathcal{C}}
      +\mathbf{L}^{y}_{\mathcal{C}}\big)
      +\frac{1}{j\omega}\,\boldsymbol{\Delta}_{\mathcal{C}}^{\mathsf{T}}
       \mathbf{P}_{\mathcal{C}}\boldsymbol{\Delta}_{\mathcal{C}},
    \label{eq:Za}\\
    \mathbf{Y}^{a}&=s\left[j\omega\big(\mathbf{L}^{x}_{\mathcal{A}}
      +\mathbf{L}^{y}_{\mathcal{A}}\big)
      +\frac{1}{j\omega}\,\boldsymbol{\Delta}_{\mathcal{A}}^{\mathsf{T}}
       \mathbf{P}_{\mathcal{A}}\boldsymbol{\Delta}_{\mathcal{A}}\right],
    \label{eq:Ya}
\end{align}
where $\boldsymbol{\Delta}$ is the face--edge incidence matrix of the
corresponding mesh, i.e., the discrete divergence that maps the edge
coefficients to the triangle charges, $\mathbf{L}^{\gamma}$ couples the
$\gamma$ components of the basis functions, and $\mathbf{P}$ couples unit
charges on the triangles. For instance, denoting by $\Pi_{k}$ the
unit-charge pulse on the triangle $T_{k}$, equal to $1/A_{k}$ on $T_{k}$ and
zero elsewhere, the entries of $\mathbf{P}_{\mathcal{C}}$ read
\begin{equation}
    \big[\mathbf{P}_{\mathcal{C}}\big]_{kl}
    =\int_{T_{k}}\int_{T_{l}}\Pi_{k}(\mathbf{r})\,
      g_{\phi}^{\mathrm{cav}}(\mathbf{r},\mathbf{r}')\,
      \Pi_{l}(\mathbf{r}')\,\mathrm{d}\mathbf{r}'\mathrm{d}\mathbf{r},
    \label{eq:P-entry}
\end{equation}
where the kernel includes the source and all its images,
\begin{multline}
    g_{\phi}^{\mathrm{cav}}(\mathbf{r},\mathbf{r}')
    =\frac{1}{2\pi(\varepsilon_{-}+\varepsilon_{+})}\\
     \times\sum_{p,q\in\mathbb{Z}}\;\sum_{s_x,s_y=\pm1}
     \frac{w(s_x,s_y)}{|\boldsymbol{\rho}-\boldsymbol{\rho}'_{pq,s_xs_y}|}.
    \label{eq:g-cav}
\end{multline}
Here, $\boldsymbol{\rho}=(x,y)$, the source and its images lie at
$\boldsymbol{\rho}'_{pq,s_xs_y}=(2pa+s_xx',\,2qb+s_yy')$, and
$w(s_x,s_y)=s_xs_y$, so that each reflection in a wall reverses the sign of
the charge. 
%
%
To evaluate~\eqref{eq:P-entry}, we split the scalar-potential matrix
as $\mathbf{P}_{\mathcal{C}}=\mathbf{P}_{\mathcal{C}}^{0}
+\mathbf{P}_{\mathcal{C}}^{\mathrm{img}}$. The direct source
$(p,q,s_x,s_y)=(0,0,+1,+1)$ in~\eqref{eq:g-cav} gives
$\mathbf{P}_{\mathcal{C}}^{0}$, evaluated by singular quadrature.
The remaining terms are summed by the Ewald method to obtain
$\mathbf{P}_{\mathcal{C}}^{\mathrm{img}}$.
To assemble $\mathbf{L}^{\gamma}$, replace
the pulses in~\eqref{eq:P-entry} with the $\gamma$ components of the RWG
functions and use the static vector potential Green's function with its wall images. For the Aperture IE, use
the same kernels on $\mathcal A$ with the magnetic parities of
Table~\ref{tab:parities}, and apply $s$ as in~\eqref{eq:Ya}.

\begin{table}[!t]
\centering
\caption{Sign patterns of the images. O: odd reflection (sign reversed);
E: even reflection (sign kept). First letter: walls at $x=0,a$; second
letter: walls at $y=0,b$.}
\label{tab:parities}
\begin{tabular}{lcc}
\hline
 & Metal-IE & Aperture-IE\\
\hline
$x$ component & EO & OE\\
$y$ component & OE & EO\\
charge        & OO & EE\\
\hline
\end{tabular}
\end{table}

\newcommand{\chargepanel}[3]{%
\begin{tikzpicture}[x=1cm,y=1cm]
  \def\A{1.5}\def\B{1.1}\def\xs{1.0}\def\ys{0.50}\def\E{0.18}
  \def\xt{0.38}\def\yt{0.80}
  \fill[gray!22] (0,0) rectangle (\A,\B);
  \foreach \X in {-\A,0,\A}
    \draw[densely dashed,gray!70] (\X,-\B-\E) -- (\X,\B+\E);
  \foreach \Y in {-\B,0,\B}
    \draw[densely dashed,gray!70] (-\A-\E,\Y) -- (\A+\E,\Y);
  \draw[thick] (0,0) rectangle (\A,\B);
  \draw[-{Latex[length=1.2mm]},gray!75,line width=0.5pt]
    (-\xs,\ys) to[bend left=18] (\xt-0.07,\yt-0.02);
  \draw[-{Latex[length=1.2mm]},gray!75,line width=0.5pt]
    (\xs,-\ys) to[bend right=12] (\xt+0.03,\yt-0.08);
  \draw[-{Latex[length=1.2mm]},gray!75,line width=0.5pt]
    (-\xs,-\ys) to[bend left=8] (\xt-0.05,\yt-0.07);
  \draw[-{Latex[length=1.2mm]},line width=0.7pt]
    (\xs,\ys) to[bend right=25] (\xt+0.07,\yt);
  \node[font=\tiny,fill=gray!22,inner sep=0.4pt] at (1.08,0.93)
    {$\mathbf{P}^{0}_{#3}$};
  \node[font=\tiny,text=black!70,fill=white,inner sep=0.4pt]
    at (-0.62,0.95) {$\mathbf{P}^{\mathrm{img}}_{#3}$};
  \node[font=\tiny,text=black!70,fill=white,inner sep=0.4pt]
    at (-0.58,0.02) {$\mathbf{P}^{\mathrm{img}}_{#3}$};
  \node[font=\tiny,text=black!70,fill=gray!22,inner sep=0.4pt]
    at (0.60,0.27) {$\mathbf{P}^{\mathrm{img}}_{#3}$};
  \fill (\xt,\yt) circle (0.05);
  \node[font=\tiny,anchor=south] at (\xt,\yt+0.04) {$\mathbf{r}$};
  \foreach \sx/\sy/\c in {#2}{
    \pgfmathsetmacro{\src}{(\sx==1 && \sy==1) ? 1 : 0}
    \ifdim\src pt=1pt \def\col{black}\else\def\col{black!55}\fi
    \node[circle,draw=\col,text=\col,inner sep=0pt,minimum size=2.7mm,
          font=\tiny,fill=white] at ({\sx*\xs},{\sy*\ys}) {$\c$};
  }
  \node[font=\tiny,anchor=west] at (\xs+0.12,\ys) {$\mathbf{r}'$};
  \node[font=\scriptsize,anchor=south east] at (\A-0.03,0.01) {$\mathcal{R}$};
  \node[font=\tiny,anchor=north west] at (0.02,-0.02) {$(0,0)$};
  \node[font=\footnotesize] at (0,-\B-0.45) {#1};
\end{tikzpicture}}

\begin{figure}[!t]
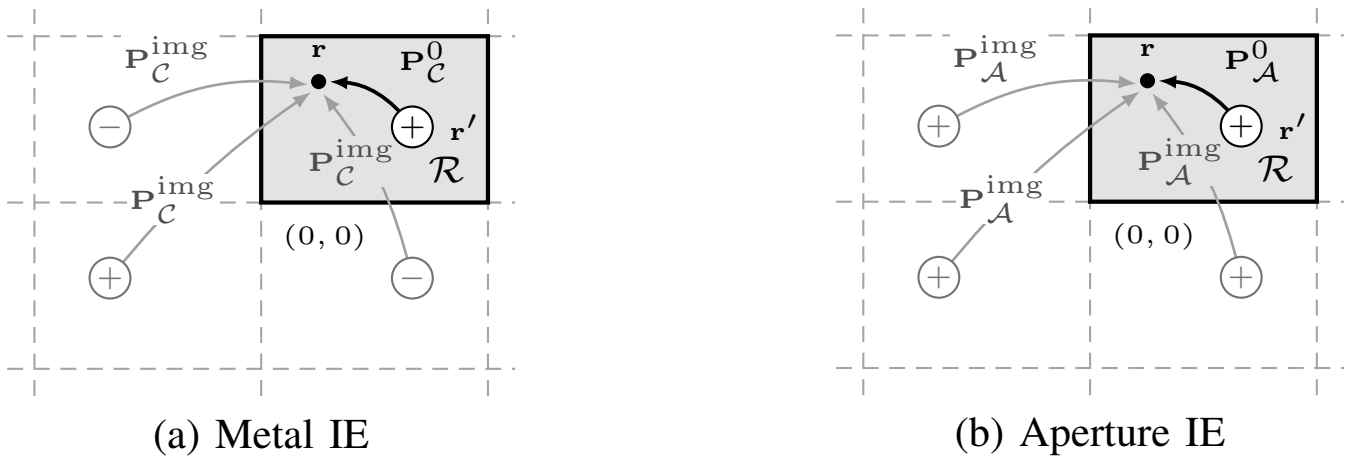

\centering
\chargepanel{(a) Metal IE}{1/1/+, -1/1/-, 1/-1/-, -1/-1/+}{\mathcal{C}}%
\hfill
\chargepanel{(b) Aperture IE}{1/1/+, -1/1/+, 1/-1/+, -1/-1/+}{\mathcal{A}}%
\caption{Top view of the point charge at $\mathbf{r}'$ and of its images in
the lateral walls, within one $2a\times2b$ cell of the image lattice. The
shaded rectangle is the cavity cross-section $\mathcal{R}$ and the dashed
lines are the walls; the images repeat with periods $2a$ and $2b$. The
potential at $\mathbf{r}$ is the sum of the direct contribution (black),
which enters $\mathbf{P}^{0}$, and of the image contributions (gray), which
enter $\mathbf{P}^{\mathrm{img}}$. Each reflection reverses the sign of the
charge in the Metal-IE formulation (a), whereas all the images are positive
in the Aperture-IE formulation (b).}
\label{fig:images}
\end{figure}

\subsection{Ewald Summation of the Image Series}
\label{sec:ewald}

The $1/R$ decay of the static kernels makes direct summation of the
wall images inefficient.
Ewald summation~\cite{jordan1986ewald,park1997shielded,delacruz2023ewald}
splits the image kernel using
\begin{equation}
    \frac{1}{R}=\frac{\operatorname{erfc}(\eta R)}{R}
               +\frac{\operatorname{erf}(\eta R)}{R},
    \qquad \eta>0.
    \label{eq:erf-split}
\end{equation}
The first term decays rapidly in space. Poisson summation converts the
second term on the full lattice into a rapidly convergent Fourier series.
That series includes the smooth part of the direct source, which is
subtracted because the full direct contribution is already included in
$\mathbf{P}_{\mathcal C}^{0}$. For Metal IE charges, this leads to
\begin{equation}
    \mathbf{P}^{\mathrm{img}}_{\mathcal{C}}
    =\frac{1}{2\pi(\varepsilon_{-}+\varepsilon_{+})}
     \Big(\mathbf{P}^{\mathrm{real}}
     +\hat{\boldsymbol{\Phi}}\,\mathbf{K}\,\hat{\boldsymbol{\Phi}}^{\mathsf{T}}
     -\mathbf{P}^{\mathrm{erf}}\Big).
    \label{eq:Pimg-ewald}
\end{equation}
Here $\mathbf{P}^{\mathrm{real}}$ is the sum of the Galerkin matrices
for the kernels $w_i\operatorname{erfc}(\eta R_i)/R_i$ over the
non-direct images, where $R_i$ is the distance to image $i$ and $w_i$
is its weight. The matrix $\mathbf{P}^{\mathrm{erf}}$ is assembled with
the kernel $\operatorname{erf}(\eta R_0)/R_0$, where
$R_0=|\boldsymbol{\rho}-\boldsymbol{\rho}'|$. For coincident points
($\boldsymbol{\rho}=\boldsymbol{\rho}'$), the kernel is evaluated using
its limit $2\eta/\sqrt{\pi}$.

The Fourier contribution uses the triangle averages
$[\hat{\boldsymbol{\Phi}}]_{k,uv}=\int_{T_k}\Pi_k\,\Phi_{uv}\,
\mathrm{d}\mathbf{r}$ and the diagonal weights
$\mathbf{K}=\operatorname{diag}(16c(g_{uv}))$, where
$\Phi_{uv}(\boldsymbol{\rho})=\sin(u\pi x/a)\sin(v\pi y/b)$ for
$u,v\geq1$, $g_{uv}=\sqrt{(u\pi/a)^2+(v\pi/b)^2}$, and
\begin{equation}
    c(g)=\frac{\pi}{2ab}\,\frac{\operatorname{erfc}(g/(2\eta))}{g}.
    \label{eq:ewald-coeff}
\end{equation}
The parameter $\eta$ balances the two sums. The real- and reciprocal-space
cutoffs are set by the decay of $\operatorname{erfc}(\eta R)$ and
$\operatorname{erfc}(g/(2\eta))$, respectively.

For the other kernels, the image weights and the sine or cosine
factors corresponding to Table~\ref{tab:parities} are used. A cosine index may
be zero, in which case the Fourier weight is $8c(g_{uv})$ when exactly
one index is zero. For the EE aperture charge kernel,  the $(0,0)$
mode is omitted. Its constant contribution cancels in~\eqref{eq:Ya} because the
columns of $\boldsymbol{\Delta}_{\mathcal A}$ sum to zero.

\subsection{Ports, Concentrated Branches, and Air Bridges}
\label{sec:ports}

\subsubsection{Ports and Concentrated Branches}

In the Aperture IE, the voltage along the oriented branch segment
$\Gamma_\ell$ is $v_\ell=\mathbf{q}_\ell^{\mathsf T}\mathbf{V}$, where
\begin{equation}
    [\mathbf{q}_\ell]_j =
    \int_{\Gamma_\ell\cap\mathcal{A}}
    (\hat{\mathbf{z}}\times\mathbf{f}_j)\cdot\mathrm{d}\mathbf{r}.
\end{equation}
For a rectangular gap port, the integral is averaged over parallel
paths across the gap. Collecting these functionals in $\mathbf{Q}$
gives
\begin{equation}
    \begin{bmatrix}
        \mathbf{Y}^{(M,N)}_{\mathrm{c}} & -\mathbf{Q}\\
        -\mathbf{Q}^{\mathsf T} & -\mathbf{Z}_{\mathrm{b}}
    \end{bmatrix}
    \begin{bmatrix}\mathbf{V}\\\mathbf{I}_{\mathrm{b}}\end{bmatrix}
    =
    \begin{bmatrix}\mathbf{I}\\-\mathbf{V}_{\mathrm{s}}\end{bmatrix},
    \label{eq:aperture-branches}
\end{equation}
where $\mathbf{I}_{\mathrm{b}}$ contains the injected branch currents,
$\mathbf{Z}_{\mathrm{b}}$ the series impedances, and
$\mathbf{V}_{\mathrm{s}}$ the source voltages. A gap port driven by a
prescribed voltage $V_0$ has zero series impedance and gives
$Z_{\mathrm{port}}=V_0/I_{\mathrm{port}}$, where $I_{\mathrm{port}}$
is the port current.

In the Metal IE, a gap port pairs two terminal half-RWGs into one
current unknown. Each concentrated branch adds one column to the
face--edge incidence matrix, with opposite signs at its terminals.
A branch with zero impedance and zero source voltage represents
an ideal ground tie.

\subsubsection{Air-Bridge Model}

In both formulations, the electric surface current on the air bridge
is an additional unknown. We mesh the PEC deck and its two vertical
end walls as a single folded surface $\mathcal{S}_{\mathrm{br}}$ and
expand the current in RWG functions on that surface. The bridge
discretization augments the existing chip discretizations of
$\mathbf{M}_S$ on the apertures $\mathcal{A}$ in the Aperture IE and
$\mathbf{J}_S$ on the metallization $\mathcal{C}$ in the Metal IE.

In the Metal IE, we use the static Green's function of the local
air--substrate interface to approximate the bridge self-impedance
matrix $\mathbf{Z}_{\mathrm{br}}$ and the coupling between the bridge
and the chip current $\mathbf{J}_S$. A zero-impedance concentrated
branch carries the through current between the two chip terminals
of each bridge.

In the Aperture IE, we also compute the bridge impedance matrix
$\mathbf{Z}_{\mathrm{br}}$ with static PEC-image kernels. The
slot-bridge coupling is also evaluated in the static approximation,
\begin{equation}
    [\mathbf{C}]_{mn} =
    \int_{\mathcal{S}_{\mathrm{br}}}
    \mathbf{g}_n\cdot\mathbf{E}_m^{\uparrow}\,\mathrm{d}\mathbf{r},
\end{equation}
where $\mathbf{E}_m^{\uparrow}$ is the electric field above the PEC
plane due to aperture RWG $m$, evaluated in the static limit of the
half-space Green's function.
 The bridge basis functions $\mathbf{g}_n$ are RWGs, with half-RWGs used along the edges where the bridge walls
meet the chip's PEC plane. The blocks $\mathbf{C}$,
$\mathbf{C}^{\mathsf T}$, and $-\mathbf{Z}_{\mathrm{br}}$ augment
\eqref{eq:aperture-branches}.

The local static approximation exploits the small electrical size
of the bridges. Further dielectric interfaces and enclosure-wall
images can be included through the corresponding shielded layered
kernels. Benchmark~B3 assesses the local approximation against FEM.

\subsection{Frequency-Invariant Factorization}
\label{sec:sweep}

For a fixed mesh, layer stack, and modal cutoff, both solvers compute
the modal projections, static Galerkin matrices, and geometric port
and branch data once. At each frequency, they evaluate the modal
weights and branch impedances, scale the static terms by $j\omega$
and $1/(j\omega)$, and assemble and solve the system by dense LU
factorization. This reuse is particularly beneficial for the densely
sampled sweeps needed for impedance-based quantization.


\section{Numerical Results}
\label{sec:results}

\begin{figure} [t!]
    \centering
    \includegraphics[width=1\linewidth]{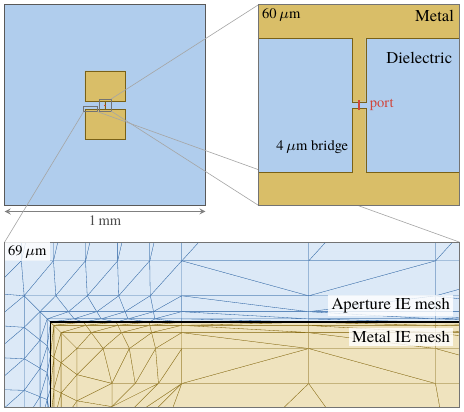}
    \caption{Geometry of the described two-pads B1 configuration. A detail of the mesh generated at one of the pad corners is shown. As can be seen, the triangulation is refined around domain boundaries.}
    \label{fig:divergence_and_mesh}
\end{figure}

The following section reports numerical results obtained from four benchmark problems of increasing complexity: from a first simpler configuration to a full-package, 6-qubit real device.
Simulations were run on a workstation equipped with a 44-core, 88-thread Intel Xeon w9-3575X processor and 1 TB of RAM.
The modal cutoffs are set to $M=N=9$ for the first simpler benchmark and to $M=N=15$ for the other cases, while the Ewald splitting parameter is obtained as $\eta=4/min(a,b)$ and the real and reciprocal-space sums are truncated at a tolerance of $10^{-8}$.
All proposed IE solvers are implemented in Python; computationally intensive kernels (modal projections, matrix assembly and the real-space Ewald image sums) are written in Fortran, parallelized with OpenMP, and called from Python as a compiled extension module. The commercial FEM solver COMSOL Multiphysics 6.4 is used as an independent reference. COMSOL solves the vector wave equation for the electric field (E-field formulation), discretized with curl-conforming Nédélec (edge) elements. 
The planar meshes are refined at domain edges to resolve singularities
in the tangential electric field and surface charge density
(Fig.~\ref{fig:divergence_and_mesh}). A single parameter $h$ controls
all mesh length scales, with larger values giving finer meshes.

\subsection{Benchmark B1: Two-Pad Configuration}

Benchmark B1 consists of two rectangular metal pads at the center of
a silicon chip (Fig.~\ref{fig:divergence_and_mesh}). A $2\,\mu\mathrm{m}$ gap
between the facing edges defines the port. The chip is enclosed in a
cubic box with 1~mm sides. The stack consists of a 0.5~mm silicon substrate and a 0.5~mm air layer
above it, with the metal pads at their interface.

\begin{figure} [t!]
    \centering
    \includegraphics[width=1\linewidth]{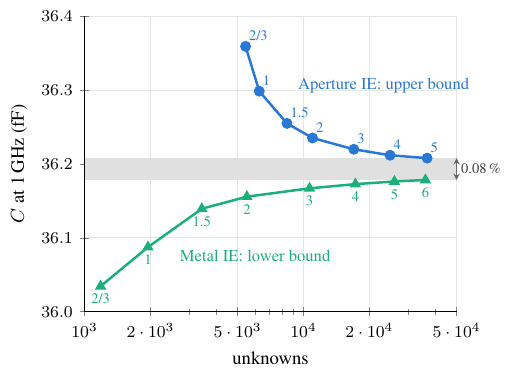}
    \caption{The two IE approaches converge from opposite sides to a common value for the capacitance seen by the central gap port, as expected theoretically, providing a guaranteed interval for this quantity. Simulations are performed on B1.}
    \label{fig:boundsB1}
\end{figure}

For each IE formulation, we compute the capacitance $C$ from the imaginary part of $Z(\omega)$ seen at the
port at 1~GHz on a sequence of progressively refined meshes.
Fig.~\ref{fig:boundsB1} shows the resulting capacitance estimates, with
each marker labeled by the mesh size parameter $h$. For the mesh sequences in Fig.~\ref{fig:boundsB1}, the Metal IE approaches
the common capacitance limit monotonically from below, and the Aperture IE
from above. This ordering is consistent with the complementary variational
bounds on electrostatic capacitance~\cite[Sec.~3]{medinahorno1985}.

The metallization covers about 6\% of the chip plane in B1. At comparable
accuracy, the Metal IE therefore requires fewer unknowns and runs faster.

\begin{figure} [t!]
    \centering
    \includegraphics[width=1\linewidth]{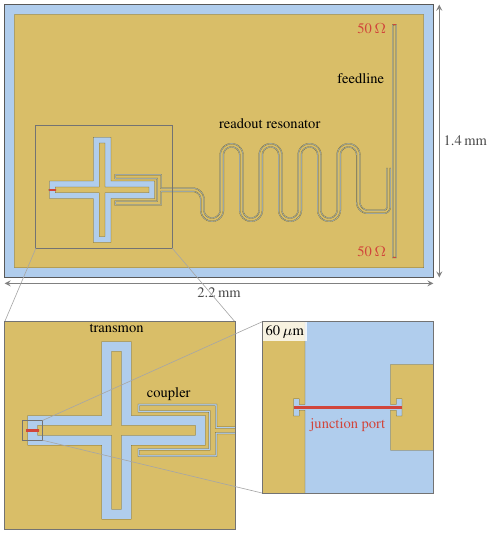}
    \caption{Geometry of the representative qubit cell in
Benchmark~B2. The cell comprises a cross-shaped transmon, its readout
resonator, and a feedline terminated in $50\,\Omega$ at both ends.
Metallization covers more than 90\% of the chip plane.}
    \label{fig:geometryB3}
\end{figure}

\subsection{Benchmark B2: Representative Qubit Cell}

Benchmark B2 is a single-qubit cell extracted from the MIT Lincoln
Laboratory \emph{standard candle chip}, fabricated through the MIT-LL
SQUILL foundry program. The full chip is analyzed in Benchmark~B4.
As shown in Fig.~\ref{fig:geometryB3}, the silicon substrate lies
between two air layers inside a cavity of dimensions
$2.2\times1.4\times2.54$~mm. From the lower to the upper PEC wall, the 2.54~mm stack consists of
0.9~mm of air, a 0.75~mm
silicon substrate ($\varepsilon_r=11.45$), and
0.89~mm of air. A $50\,\mu\mathrm{m}$-wide dielectric
margin separates the metallization from the lateral walls. The port
spans the Josephson-junction gap at the qubit cross, and both ends of
the feedline are terminated in $50\,\Omega$.

\begin{figure} [t!]
    \centering
    \includegraphics[width=1\linewidth]{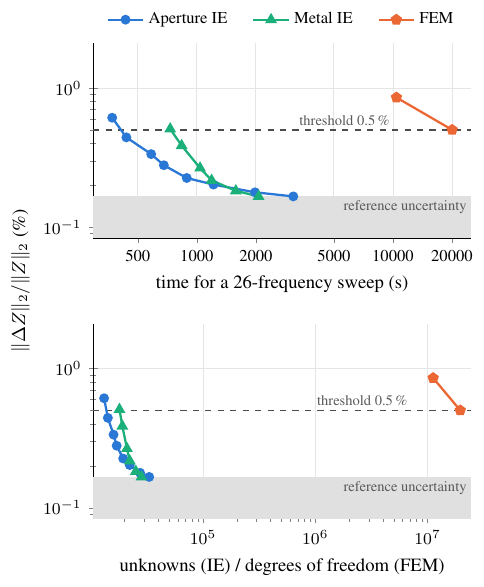}
    \caption{Mesh convergence for Benchmark~B2. The relative change in port impedance in~\eqref{eq:errorZ} is plotted against the 26-point sweep time (top) and the number of unknowns or degrees of freedom (bottom). The horizontal line marks the $0.5\%$ convergence target.
The shaded band ($\pm0.17\%$) is based on the discrepancy between the
finest Aperture IE and Metal IE solutions.}
    \label{fig:convergenceB3}
\end{figure}

The port impedance $Z(\omega)$ is computed at 26 frequencies from
3.5 to 8~GHz for subsequent black-box quantization. Mesh convergence
is evaluated over using the relative change
between successive refinements,
\begin{equation}
    \epsilon_Z=
    \frac{\lVert\mathbf{Z}-\mathbf{Z}_{\mathrm{ref}}\rVert_2}
         {\lVert\mathbf{Z}_{\mathrm{ref}}\rVert_2},
    \label{eq:errorZ}
\end{equation}
where $\mathbf{Z}$ and $\mathbf{Z}_{\mathrm{ref}}$ collect the
impedance samples on the current and preceding coarser meshes.
Fig.~\ref{fig:convergenceB3} compares the IE and FEM convergence
curves. The shaded band of $\pm0.17\%$ is based on the discrepancy
between the finest Metal and Aperture IE solutions. 
The metallization covers more than 90\% of the chip plane in B2.
At the mesh levels that meet the $0.5\%$ convergence criterion, the
Aperture IE uses fewer unknowns and reduces both preparation and
per-frequency costs (Table~\ref{tab:PECvsApertureTime}). It completes
the sweep in 447~s, compared with 864~s for the Metal IE. The FEM
run closest to the convergence target takes 5.6~h and reaches
$\epsilon_Z=0.501\%$, giving a sweep speedup of about $45\times$ for
the Aperture IE at a similar level of mesh convergence.

\begin{table}[t!]
    \centering
    \caption{B2: Time per phase of the two IE solvers and FEM reference at comparable levels of mesh convergence. Per-frequency times averaged over the sweep}
    \label{tab:PECvsApertureTime}
    \begin{tabular}{c|c|c|c}
         \textbf{Phase} & \textbf{Aperture} & \textbf{Metal} & \textbf{FEM}\\
         \hline
          Frequency-independent preparation [s] & & & \\
          mesh, topology, setup & 0.0 & 0.0 & 1044.0\\
          branch terms & 0.0 & 18.4 & --\\
          modal projection of the RWGs & 1.8 & 2.2 & --\\
          direct static kernels & 15.2 & 27.7 & --\\
          wall images (Ewald) & 115.2 & 142.0 & --\\
          static-kernel combination & 1.6 & 2.6 & --\\
          \textbf{Total preparation time} & \textbf{133.8} & \textbf{192.9} & \textbf{1044.0}\\
          \hline
          Frequency-dependent operations [s] & & &\\
          modal weights of the stack & 0.00 & 0.00 & --\\
          modal congruence (RWG block) & 5.09 & 10.76 & --\\
          static completion & 0.61 & 1.09 & --\\
          branch terms & 0.00 & 0.05 & --\\
          symmetrization & 0.69 & 1.00 & --\\
          dense LU factorization & 5.19 & 12.18 & --\\
          LU substitutions (sources and ports) & 0.06 & 0.10 & --\\
          diagnostics (relative residual) & 0.41 & 0.64 & --\\
          \textbf{Total time per frequency} & \textbf{12.05} & \textbf{25.82} & \textbf{731.0}\\
          \hline
          \textbf{Total time (prep. + 26 freq.) [s]} & \textbf{447} & \textbf{864} & \textbf{20050}\\
          \textbf{Peak memory [GB]} & \textbf{13.1} & \textbf{24.7} & \textbf{270.6}\\
          \textbf{Relative change $\epsilon_Z$ (\%)} & \textbf{0.442} & \textbf{0.386} & \textbf{0.501}\\
    \end{tabular}
\end{table}

\begin{figure} [t!]
    \centering
    \includegraphics[width=1\linewidth]{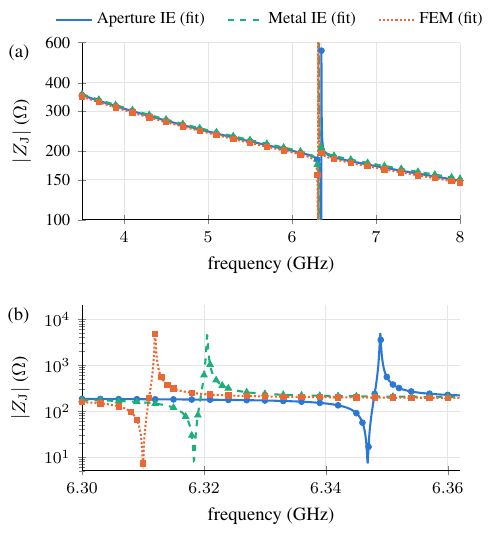}
    \caption{Port impedance module computed by the two proposed IE solvers and by the FEM reference. a) Full fit of the computed samples on the band of interest (3.50-8.00 GHz); b) The same quantity around the reported 6.33 GHz, showing the zero/pole pairs identifying the readout resonator frequency.Values in Table \ref{tab:B2-quantum} for $f_r$ are dressed values, about 2 MHz above the peak in $\lvert Z_J \rvert$.}
    \label{fig:ZfitB2}
\end{figure}

\subsubsection{Extracted Quantum Parameters}

For this test case, we also apply black-box quantization~\cite{nigg2012bbq} to the
junction-port response from each solver. Table~\ref{tab:B2-quantum}
compares the qubit transition frequency $f_{01}$ (dressed) evaluated for Josephson Inductance of $L_J=9.686$ nH, the anharmonicity
$\alpha=f_{12}-f_{01}$, the resonator frequency $f_r$ and the ratio between the qubit--readout cross-Kerr coefficient $\chi_{qr}$, (expressed as the shift in $f_{01}$ per readout photon) and the resonator linewidth $\kappa$. These values are evaluated as in \cite{nigg2012bbq} and are all fundamental quantities in the design process of dispersive-readout quantum devices ~\cite{gambetta2008}.

\begin{table}[t!]
    \centering
    \caption{Quantum parameters extracted for the B2 qubit cell.}
    \label{tab:B2-quantum}
    \begin{tabular}{lccc}
        \hline
        Parameter & Metal IE & Aperture IE & FEM \\
        \hline
        $f_{01}$ (GHz)    & 4.3690 & 4.3467 & 4.3164 \\
        $\alpha$ (MHz)  & -147.1 & -144.5 & -142.2 \\
        $f_{r}$ (GHz) & 6.3205 & 6.3509 & 6.3139 \\
        $\lvert \chi_{qr} \rvert/\kappa$ & 3.13 & 3.15 & 3.19 \\
        \hline
    \end{tabular}
\end{table}




\subsection{Benchmark B3: Including Air Bridges}
\begin{figure} [t!]
    \centering
    \includegraphics[width=1\linewidth]{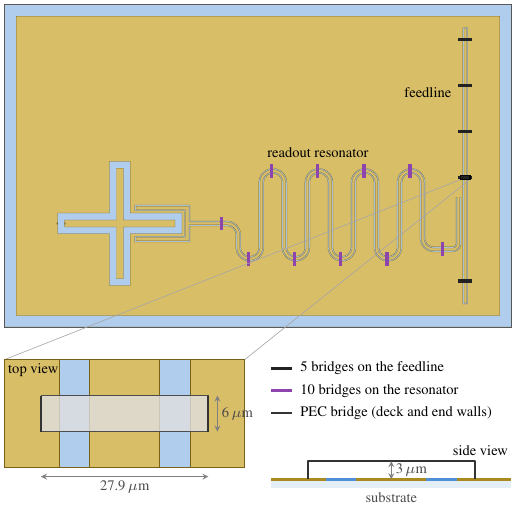}
\caption{Air-bridge placement in the B2 layout. Five bridges cross the
feedline, and ten are placed at bends in the readout resonator.
The lower panels show the three-dimensional geometry of one bridge.}
    \label{fig:airbridgesB3}
\end{figure}

In real quantum processors, air bridges are almost always added to the planar chip geometry; they are needed, among all possible applications, to keep ground planes at the same potential and to suppress unwanted slot modes in coplanar CPW \cite{ponchak2005}. The fact that their presence can influence the chip behavior is known in the literature, even though it is not easy to quantify these effects due to modeling limitations \cite{chen2014}.
Two bridge configurations are proposed: case B, with 5 bridges added along the feedline section, and case C, with 10 more air bridges on the resonator, for a total of 15 air bridges added to the original B2 geometry (reference case A). Fig. \ref{fig:airbridgesB3} shows the position of the inserted air bridges and how these components are explicitly modeled. Table \ref{tab:parametersB3} reports the shift in resonator frequency $f_r$  and the relative variation in $\kappa$ for both B and C configurations with respect to A,  as well as the computation time. 

\begin{table}[!t]
    \centering
    \caption{Variation of quantities of interest in B3 (air bridges added) with respect to B2 (no air bridges).}
    \label{tab:parametersB3}
    \begin{tabular}{lccc}
    \hline
         Quantity & Metal IE & Aperture IE & FEM \\
         \hline
         $\Delta f_r$, B (MHz) & +4.01 & +3.66 & +3.47\\
         $\Delta f_r$, C (MHz)& -0.21 & -0.69 & -0.27\\
         $\Delta\kappa/\kappa$, B & -12.8\% & -13.8\% & -13.1\%\\
         $\Delta\kappa/\kappa$, C & -37.0\% & -37.9\% & -37.2\%\\
         
         $\Delta N_{Dof}$,C & +8.3\% & +11.3\% & +6.9\% \\
         \hline
    \end{tabular}
\end{table}

The five feedline bridges in case~B raise the readout resonance by
3.47--4.01~MHz. Adding the ten resonator bridges in case~C nearly
cancels this increase, leaving the resonance 0.21--0.69~MHz below
its value in case~A. The three solvers predict consistent linewidth
reductions of 12.8--13.8\% in case~B and 37.0--37.9\% in case~C. 

\subsection{Benchmark B4: Full Processor}

\begin{figure}
    \centering
    \includegraphics[width=1\linewidth]{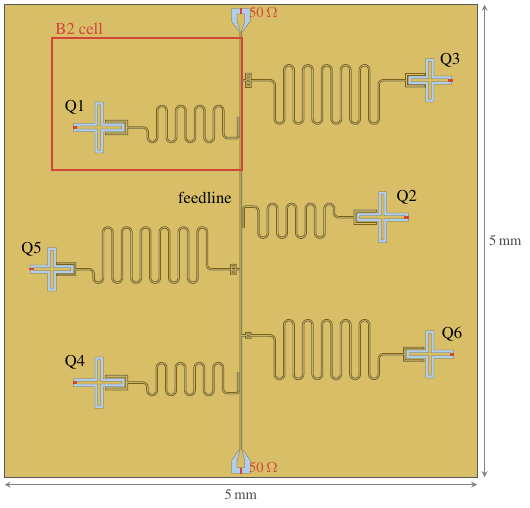}
    \caption{Complete geometry of the described WM1 6-qubit full chip. The cell extracted as a starting point for benchmark B2 is highlighted.}
    \label{fig:geometryWM1}
\end{figure}

Benchmark B4 models the full processor from which the single-qubit
cell of B2 was extracted. The electromagnetic model includes the
entire chip layout and its shielded layer stack
(Fig.~\ref{fig:geometryWM1}). We evaluate the impedance at the junction
port of the same transmon studied in B2, now with the rest of the
processor included in the field problem.

Both IE solvers completed the full-processor sweep on the benchmark
workstation. The FEM runs attempted on the same machine yielded
no converged solution within the available memory. The sweep covers 3.5-8 GHz as for B2. Table~\ref{tab:B4-timings} reports the size of
each IE system, the preparation time, the solution time per frequency point, and the peak memory.

\begin{table}[t!]
    \centering
    \caption{Computational cost of a single-frequency B4 solution. \\Mesh at $h=1$.}
    \label{tab:B4-timings}
    \begin{tabular}{lcc}
        \hline
        Quantity & Metal IE & Aperture IE \\
        \hline
        RWG unknowns $N$                  & 129270 & 68776 \\
        Preparation time (s)              & 8937 & 1804 \\
        Time per frequency point (s) & 3798 & 656 \\
        Peak memory (GB)                   & 807.0 & 230.7 \\
        \hline
    \end{tabular}
\end{table}

Using the same black-box quantization procedure as in B2, we extract
$f_{01}$, $\alpha$, and the qubit--readout cross-Kerr coefficient
$\chi_{qr}$ from the B4 response. Table~\ref{tab:B4-quantum} compares
the isolated-cell and full-processor values for the Aperture IE formulation.

\begin{table}[t!]
    \centering
    \caption{Quantum parameters of the same cell modeled in isolation
    (B2) and within the full processor (B4). Data are obtained from an Aperture IE run at $h=1$.}
    \label{tab:B4-quantum}
    \begin{tabular}{lcc}
        \hline
        Parameter & B2 & B4 \\
        \hline
        $f_{01}$ (GHz)     & 4.3467 & 4.3343 \\
        $\alpha$ (MHz)    & -144.5 & -143.8 \\
        $\chi_{qr}$ (kHz) & -517.9 & -494.0 \\
        \hline
    \end{tabular}
\end{table}
Including the full processor changes $f_{01}$ and $|\alpha|$ by less
than 0.5\% relative to the isolated cell. The magnitude of the
qubit--readout cross-Kerr coefficient $|\chi_{qr}|$ decreases by 4.6\%,
the largest relative change among the extracted parameters.

\section{Conclusion}

We presented complementary Metal and Aperture IEs for driven
full-wave analysis of shielded planar superconducting circuits.
Static completion and reuse of frequency-independent assembly data
reduce the cost of impedance sweeps. The Metal IE was the faster IE
solver for the sparsely metallized two-pad layout. On the transmon
cell, the Aperture IE achieved a sweep speedup of about $45\times$
over FEM at comparable levels of mesh convergence.

The air-bridge surface model gave resonance-frequency and linewidth
shifts in agreement with FEM. Both IE solvers completed a junction-port
sweep on the full six-qubit processor. The cost of dense direct solves
at this scale motivates future work on hierarchical matrix compression
to reduce sweep times and memory requirements. Both solvers are
released as open-source software~\cite{metalapertureie2026}.

\bibliographystyle{IEEEtran}
\bibliography{aperture_tmtt_refs}

\end{document}